\PassOptionsToPackage{hyphens}{url}
\documentclass[sigconf, screen, nonacm]{acmart}

\usepackage{amsmath,amsfonts}
\usepackage{graphicx}
\usepackage{textcomp}
\usepackage{xcolor}
\usepackage[hyphens]{url}
\usepackage{fancyhdr}
\usepackage{hyperref}
\usepackage{algorithm}
\usepackage{algpseudocode}   
\usepackage{listings}
\usepackage{todonotes}
\usepackage{booktabs}
\usepackage{comment}
\usepackage{multirow}
\usepackage{wrapfig}
\usepackage{subcaption}
\usepackage{setspace}
\usepackage{balance}
\usepackage{tabularx}
\hypersetup{hidelinks}
\usepackage{array}
\usepackage{tikz}

  \usepackage{algorithm}
  \usepackage{algpseudocode}
  \algblockdefx{ParFor}{EndParFor}[1]{\textbf{parallel for} #1 \textbf{do}}{\textbf{end for}}
  
\DeclareRobustCommand{\full}{%
  \tikz[baseline=-0.6ex]{%
    \fill (0,0) circle[radius=0.6ex];%
  }%
}
\DeclareRobustCommand{\half}{%
  \tikz[baseline=-0.6ex]{%
    \fill (0,0.6ex) arc[start angle=90,end angle=270,
                         radius=0.6ex] -- cycle;
    \draw[line width=0.4pt] (0,0) circle[radius=0.6ex];%
  }%
}

\author{Pranav Dangi}
\affiliation{%
  \institution{National University of Singapore}
  \department{School of Computing}
  \country{Singapore}
}
\email{dangi@u.nus.edu}

\author{Supun Kuruppu}
\affiliation{%
  \institution{National University of Singapore}
  \department{School of Computing}
  \country{Singapore}
}
\email{skuruppu@u.nus.edu}

\author{Aritra Bagchi}
\affiliation{%
  \institution{National University of Singapore}
  \department{School of Computing}
  \country{Singapore}
}
\email{bagchi.aritra@nus.edu.sg}

\author{Bai Zhenyu}
\affiliation{%
  \institution{National University of Singapore}
  \department{School of Computing}
  \country{Singapore}
}
\email{zhenyu.bai@nus.edu.sg}

\author{Tulika Mitra}
\affiliation{%
  \institution{National University of Singapore}
  \department{School of Computing}
  \country{Singapore}
}
\email{dcstm@nus.edu.sg}

\begin{document}

\title{Accelerating Tiled Programs with Lazy Hardware (De)compression}



\begin{abstract}
\vspace{-1mm}
The performance of the now pervasive single program, multiple data (SPMD) or tiled programs, hinges on effectively utilising off-chip bandwidth and reusing fetched data, which in turn depends on keeping data resident in a core's local memory and sharing it over the network-on-chip (NoC). The memory bandwidth wall and the stagnation of interconnect and SRAM scaling create complementary bottlenecks of data movement and data residency. Lossless memory compression has long addressed both, but has historically been integrated at the memory controller or the last-level cache to meet the requirements of conventional cores. Tiled programs expose structured operand layouts, access orders and throughput requirements, and need no fine-grained random access. We use this as an opportunity to revisit where decompression occurs, and present \textit{Decompresso}, a consumer-centric compressed storage idiom for tiled programs. Decompresso restores addressability in compressed local memory just in time, at the program's access granularity, with a lightweight decoder tailored to each consumer. An encoder, built on Misra-Gries heavy-hitter counters on the L1 write path, builds each output tile's code at runtime, extending just in time compression to next consumers. A compression-aware compiler then turns the freed resources into schedules that were previously infeasible.

We realise Decompresso with an \textit{exponent-similarity} codec, simulated on a Tenstorrent Wormhole spatial accelerator. At a mere 1.6\% area overhead per core, Decompresso provides a gmean speedup of 25\%, and up to 28\% energy savings, across 24 kernels spanning five domains. Interestingly, compression, generally seen as a tool for alleviating memory bottlenecks, also speeds up non-memory-bound kernels by up to 10\% by enabling tiles that were previously infeasible. On GPUs, emulated on an H100, Decompresso can speed up kernels by up to 42\%, where fused software decompression either slows them down or cannot be applied. On SRAM-only accelerators like Groq LPUv1, it cuts the chips needed to hold large models by 25\% (1,800 chips) for GLM-5.3. Decompresso shows that lightweight, consumer-centric compression can be an \textit{almost} free lunch. 
\end{abstract}

\maketitle

\section{Introduction}
\vspace{-1mm}
Tiled programs, following the single program, multiple data (SPMD) programming model, are now pervasively adopted for expressing structured tensor computations across Large Language Models (LLMs), vision, robotics, and science~\cite{triton, cutlass, pallas, pytorch_helion}. These programs map naturally onto the manycore-like architectures that most programmable accelerators today have converged to~\cite{hopper, blackwell, wormhole, trainium, tpuv4, mtia}. They comprise multiple compute cores, each with matrix and vector compute units alongside a large local memory (L1) that holds operands resident, connected over a Network-on-Chip (NoC), or through a memory hierarchy in the case of GPUs. Performance on such accelerators hinges on selecting schedules, i.e., picking compute \textit{block shapes}, that maximize the reuse of data fetched on chip and thereby the effective utilization of off-chip bandwidth. This reuse is, in turn, bounded by data locality, namely the capacity of the local memories and the ability to share data on-chip. However, the memory bandwidth wall~\cite{wulf_wall, gholami_scaling}, the poor scaling of interconnects~\cite{nocscaling}, and the stagnation of SRAM density relative to logic~\cite{wu2022finflex, jones2022tsmc3nm, chang2022tsmc3nm} leave the architectures and programs facing a paradox: reuse is more necessary than ever, while the on-chip capacity and NoC bandwidth that enable it are increasingly costly.

\begin{figure}
    \centering
    \includegraphics[width=0.8\linewidth]{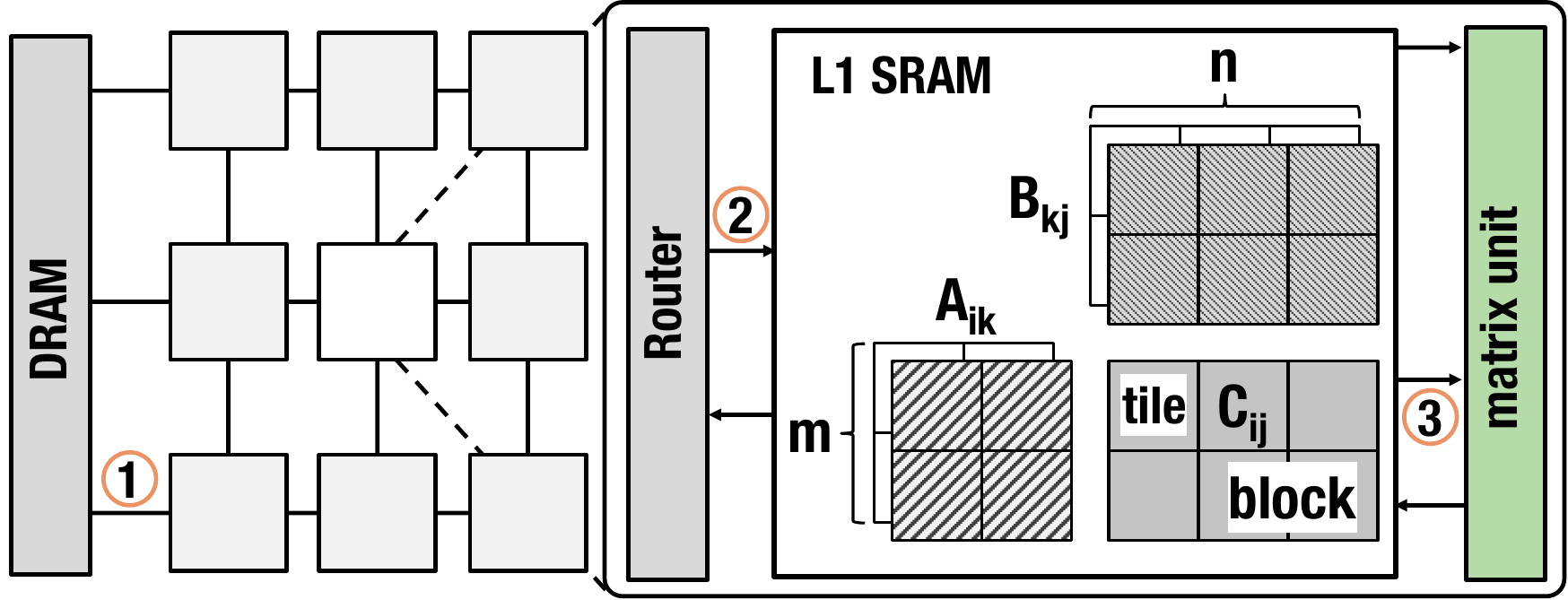}
    \caption{Points of decompression: \textcircled{1} conventionally at memctrl; with \textit{Decompresso}'s idiom, at \textcircled{2} L1 fill or \textcircled{3} consumption}
    \label{fig:decompressor_placement}
\end{figure}

Conventionally, lossless memory compression has been an elegant solution to improving off-chip bandwidth utilization and increasing on-chip data locality~\cite{fpc, bdi, sc2, hycomp, bpc, xorcache}. Such compression, however, has largely been tailored to decompress data at the memory controller (\textcircled{1} in Fig.~\ref{fig:decompressor_placement}) or the last-level cache (LLC)~\cite{lcp, dcc, compresso, morc, xorcache}. This is in part due to the arbitrary, word- or line-granular accesses of conventional processor cores, which variable-length data cannot easily serve, and partly due to strict latency requirements closer to the core, where decompression sits on the critical path. Moreover, the L1's hit rate depends more on predictive prefetching and gains far less from compression than the much larger LLC. Finally, even after decompression, a backing store such as the LLC retains the compressed copy for later reuse.

With tiled programs, however, we argue that many of these assumptions and constraints warrant revisiting. Such programs, and the programmable accelerators that run them, are largely insensitive to latency; they only need the local memory (L1) to match the throughput expected by the consuming compute units. Their operand layouts, tile transfers, and consumption order are statically and explicitly organised by the program and its schedule. Moreover, they access data only at coarse granularities, from individual tiles to slices of a tensor, and do not involve fine-grained random accesses. Their performance instead hinges on reuse enabled by larger operand \textit{blocks} resident in the core (Fig.~\ref{fig:decompressor_placement}), and shared over cores, spatially and temporally amortizing fetched data over more compute. Consequently, the L1 SRAM in each core of such accelerators now reaches hundreds of KBs, compared to the tens of KBs in conventional processors. Increasing this capacity in the face of stagnating SRAM scaling, however, comes at a substantial silicon and monetary cost. Approximately half of each Graphcore and Cerebras WSE-2 is devoted to local SRAM~\cite{cerebras, graphcore}, and Groq, TPUs, etc. all dedicate upwards of 30--40\% of their die area to SRAM~\cite{groq, tpuv4}. Finally, for architectures that rely on SRAM to hold large models~\cite{groq, cerebras}, storage capacity dictates, and inflates, the number of chips, while the compute that comes alongside is often superfluous.

\begin{table}[t]
  \centering
  \footnotesize
  \caption{Landscape of lossless compression acceleration (\full: supported; \half: partial or phase-dependent).}
  \label{tab:prior}
  \setlength{\tabcolsep}{2.2pt}
  \renewcommand{\arraystretch}{0.65}
  \begin{tabularx}{\linewidth}{
    @{}X c >{\raggedright\arraybackslash}p{1.35cm}
    c c c c c c@{}
  }
    \toprule
    & & & \multicolumn{2}{c}{Compress}
        & \multicolumn{4}{c}{Compressed through} \\
    \cmidrule(lr){4-5}
    \cmidrule(l){6-9}
    Approach & HW/SW & Scope
      & Offl. & Onl.
      & Stor. & Off- & On- & Cons- \\
    & & & & & & chip & chip & umer\\
    \midrule
    Memory compression~\cite{mxt,compresso,buddycompression, lcp, bpc}
      & HW & any kernel
      & & \full & \full & \full & & \\
    \midrule
    Cache compression~\cite{fpc,bdi,sc2,hycomp,morc,xorcache}
      & HW & any kernel
      & & \full & & \half & \half &  \\
    \midrule
    Sparse accelerators~\cite{eyerissv2, sparseacc_survey, extensor}
      & HW & zero-skipping
      & \full & \half & \full & \full & \full & \full \\
    \midrule
    LLM weights~\cite{dfloat11,neuzip}
      & SW & weight storage
      & \full & & \full & & & \\
    \midrule
    LLM weights, fused GEMM~\cite{tan2026approaching,zipserv}
      & SW & weight GEMM (some shapes)
      & \full & & \full & \half & \half & \half \\
    \midrule
    \textbf{This work}
      & HW & tiled kernels
      & \full & \full & \full & \full & \full & \full \\
    \bottomrule
  \end{tabularx}
\end{table}

Compressing the off-chip traffic alone and decompressing at the memory controller (\textcircled{1} in Fig.~\ref{fig:decompressor_placement}), like conventional architectural compression (Table~\ref{tab:prior}), does not relieve these costs; we show that it instead puts additional pressure on other on-chip resources, such as the NoC, to enable any reuse at all. Decompressing at L1 fill (\textcircled{2}) moves this boundary into the core, but still leaves L1 holding raw data and forwards shared operands uncompressed. Data must therefore stay compressed for as long as possible, ideally always, through the local memory until the point of consumption (\textcircled{3}). The prior work that reaches this point does so only partially. Fusing decompression into the main kernel~\cite{zipserv, tan2026approaching} in software naturally brings compressed data up to the local memory, but at the cost of inability to handle runtime data and portability to various kernels, shapes, and hardware. 
The closest line of work turns out to be sparse accelerators, which keep data compressed up to the consumer, but can only encode zeros, and need a sparse, zero-skipping kernel.

The predictable, coarse-grained access patterns inherent to tiled programs relax the strict, fine-grained addressability that hinders us from keeping data compressed in the core or L1, motivating us to revisit the boundary of decompression. Capitalising on this, we propose a compressed storage idiom, \textit{Decompresso}. \textit{Decompresso shows that compressed local memory can be consumer-centric. It can be designed around the consumer's expected structure and throughput demands, allowing entire operands to always remain compressed. Addressability is restored only for the portions and at granularity relevant to the consumer, and decompression happens just in time for consumption, without ever decompressing the entire storage.}

To do so, a lightweight decoder sits at the consumer port (\textcircled{2} or \textcircled{3}). It addresses data only at the coarse points where the program's schedule seeks into it, and decodes ahead in the order the consumer reads it. Since this order is predictable, everything decoded is something the program was about to consume anyway. The consumer thus remains oblivious to the compressed storage, and sees the same throughput as from uncompressed memory. Symmetrically, an encoder at each producer compresses outputs just in time, as they are written back, for their next consumer. As Table~\ref{tab:prior} shows, Decompresso is the only approach that, in hardware and for general tiled kernels, keeps data compressed until consumption and compresses runtime data online.

Actually realising this idiom under practical constraints requires co-designing the encoding, the hardware, and the compiler. Since floating-point exponents in tensor data are highly concentrated, even in bf16 and fp8~\cite{hycomp, zipnn, dfloat11, neuzip}, we use a simple \textit{exponent-similarity}-based code that trades some compression ratio compared to entropy codecs~\cite{huffman} for decoding to be cheap enough to sit at every consumer port. Then, Misra-Gries heavy-hitter counters~\cite{misra-gries} on the L1 write path find the runtime outputs tile's \textit{similar exponents} in a single pass and encode them on writeback for the next consumer. Finally, since a schedule chosen for uncompressed operand sizes leaves the freed capacity unused, we extend a CP-SAT-based scheduler~\cite{loom} to plan tiles around compressed transfers and operand footprints, \textit{enabling tilings that were previously infeasible}.

In summary, we make the following contributions:
\begin{itemize}
    \item \textit{A consumer-centric compressed storage idiom for tiled programs} that restores addressability just in time, at the program's access granularity, so operands always remain compressed in local memory.
    \item \textit{A lightweight exponent-similarity decoder} that sustains the consumer's throughput at minimal overhead.
    \item \textit{Just-in-time compression of runtime tensors}, with Misra-Gries counters on the L1 write path, encoding on writeback.
    \item \textit{Compression-aware compilation} that enables schedules infeasible without compression.
\end{itemize}


Simulated on a Tenstorrent Wormhole spatial accelerator, Decompresso, at merely 1.6\% added area per core, provides a gmean speedup of 25\%, and up to 40\%, across 24 kernels and 8 end-to-end steps spanning LLMs, vision, robotics, vector search and 3D reconstruction. Compressing only off-chip traffic yields a fraction of this before the NoC becomes the new bottleneck, keeping data compressed on-chip nearly doubles the gain for memory-bound kernels, and compressed residency in L1 with compression-aware compiling adds the rest.  Interestingly, compression also speeds up non-memory-bound kernels by up to 10\%, by enabling larger tiles with greater reuse. Emulated on an H100 GPU, Decompresso can further speed up LLM kernels by up to 42\%, where fused software decompression either slows them down or cannot be applied at all. Finally, on SRAM-only accelerators like Groq LPU v1, just-in-time decompression cuts the chips needed to hold large models such as GLM-5.3 by 25\%. We argue that this diversity of benefits is why data should stay compressed as deep into the hierarchy as possible.

\section{Background}
\label{sec:background}

  \subsection{Tiled programs and accelerators}
  \label{sec:bg_tiled}

In the SPMD paradigm, each iteration of the parallel outer loops of a program is an independent program instance, or thread, and threads execute spatially and temporally across all cores until all have executed; each core thus executes the same loop over space and time. This programming model is prevalent across widely adopted languages such as Triton~\cite{triton}, Pallas~\cite{pallas}, CUTLASS/CuTe~\cite{cutlass}, and Helion~\cite{pytorch_helion}. In such tiled languages, the programmer, compiler, or autotuner chooses the sizes of the operand blocks mapped inside each core, i.e., the \textit{block shapes}. This trades off the capacity of the core's L1 against the operand reuse, bandwidth and parallelism.
 
Take the example of an output-stationary matrix multiplication, $C=A\times B$, tiled as
$\textbf{parallel for each } (i,j):\quad C_{ij} = \textstyle\sum_{k} A_{ik}\,B_{kj}$,
where $C_{ij}$, $A_{ik}$ and $B_{kj}$ are \textit{blocks} of size $m\times n$, $m\times k_t$ and $k_t\times n$, and $(m, n)$ is the kernel's output \textit{block shape}. Each block is in turn composed of \textit{tiles}, the fixed-size units, e.g., $32\times32$, that the core's matrix unit consumes, as shown inside the L1 of a core in Fig.~\ref{fig:decompressor_placement}.
 Each $(i,j)$ is a program instance that keeps $C_{ij}$ stationary in its core and fetches $A_{ik}$ and $B_{kj}$ at each step $k$ of the reduction. Each step thus loads $(m+n)k_t$ values and performs $m\,n\,k_t$ multiply-accumulates.
 Larger blocks therefore amortise each off-chip fetch over more compute, and cores further share operand blocks with each other over space and time across the NoC, e.g., multicasting $A_{ik}$ to every core that computes on the same row $i$ of $C$. Reuse is thus governed by the residency of operands in the size of the local memory, and by the bandwidth of the NoC that shares them.

In the accelerators that run these tiled programs, each core comprises matrix and vector units alongside a local SRAM. The program explicitly controls the layout and transfers of every operand in the SRAM banks~\cite{wormhole, hopper} through DMA engines and address generation units. GPUs back their L1 (shared memory) with a shared L2. Spatial dataflow architectures such as Tenstorrent's Wormhole, Cerebras' WSE and Groq's LPU~\cite{wormhole, cerebras_wse2, groq}, on the other hand, share fetched data directly from each other's local SRAM over the NoC, which therefore carries both the traffic from off-chip and all on-chip reuse.

\subsection{Memory compression in architecture}
\label{sec:bg_memcomp}

Lossless memory compression (Table~\ref{tab:prior}) has been studied in architecture over the past two decades to improve data locality and reduce data movement. Frequent Pattern Compression (FPC)~\cite{fpc} and Base-Delta-Immediate (BDI)~\cite{bdi} exploit common value patterns and narrow deltas within a cache line, while Bit-Plane Compression (BPC)~\cite{bpc}, FP-H~\cite{hycomp} and SC$^2$~\cite{sc2} exploit the structure and statistics inherent in the data format, including floating-point formats, for higher compression ratios at a relatively higher decoding cost.

These have largely been placed at the memory controller or the LLC as discussed earlier. Prior work has sought to restore addressability even at the LLC through various techniques. For instance, compressed caches decouple tags from data to locate variable-size lines~\cite{dcc, yacc}, Linearly Compressed Pages (LCP)~\cite{lcp} compress each line of a page to a fixed target size and store lines that do not fit in an exception region, and compressed main memories such as Compresso~\cite{compresso} and Buddy Compression~\cite{buddycompression} manage the resulting variable-size pages. Commercial GPUs follow the same pattern, providing dedicated engines that decompress buffers in main memory before kernels use them~\cite{blackwell}. In all of these, data is decompressed before it reaches the consumer's local memory.

\begin{figure*}
    \centering
    \includegraphics[width=0.8\linewidth]{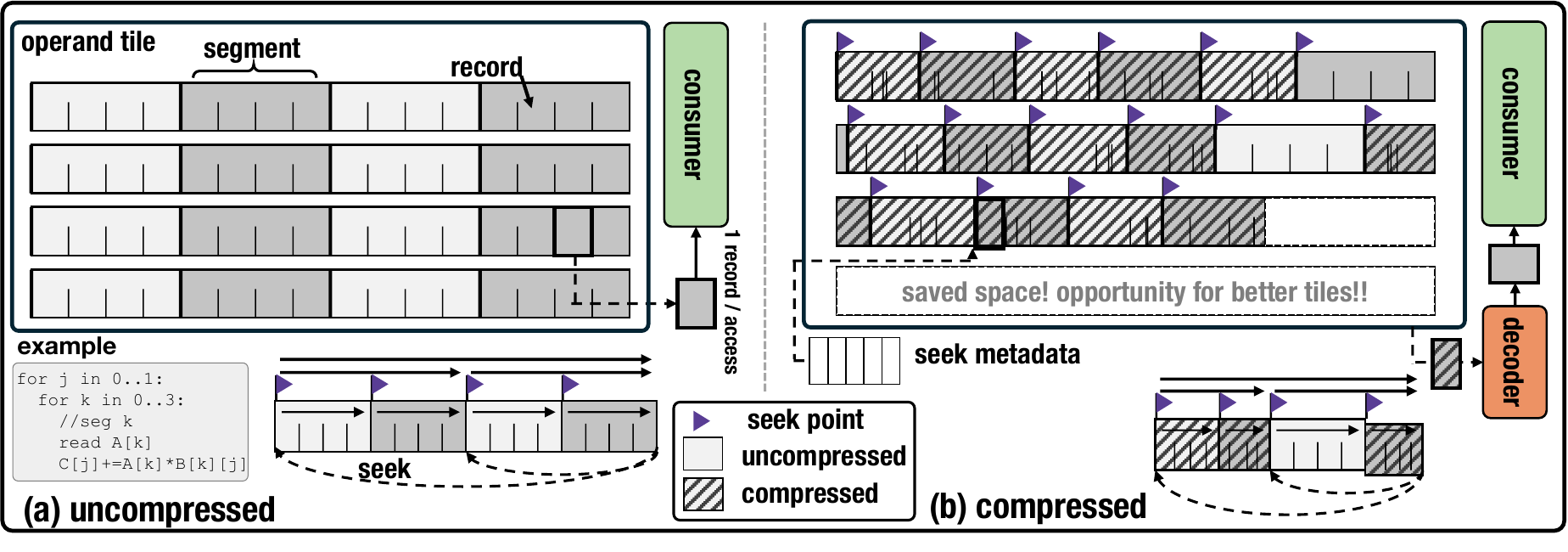}
    \caption{Left: uncompressed; Right: compressed storage idiom for tiled programs, for a tile of $A$ in $C[:,j] \mathrel{+}= A[:,k]\,B[k,j]$}
    \label{fig:storage_idiom}
\end{figure*}
\subsection{Lossless compression in ML}
\label{sec:bg_tensorcomp}

The memory demands of machine learning workloads, particularly Large Language Models (LLMs), have renewed interest in compression, especially for the memory-bound decode phase of LLM inference, which repeatedly reads the model weights and the growing Key-Value (KV) cache to generate one token at a time. Lossy techniques, such as quantising weights and KV caches~\cite{kv_quant} or dropping less important tokens~\cite{h2o_kv, snapkv}, trade accuracy for footprint and rely on model- and task-specific numerical properties. Lossless compression is complementary as it applies over and above whichever format a model already uses, without changing any value.

Recent work in LLMs has shown that even in reduced precisions like bf16 and fp8, there is substantial redundancy concentrated in the exponent. NeuZip~\cite{neuzip} and DFloat11~\cite{dfloat11} observe that the exponent bits of bf16 weights have very low entropy, ZipNN~\cite{zipnn} exploits the same skew to store and communicate the weights of large models, and ECF8~\cite{ecf8} shows that a handful of exponent values accounts for most weights across models. To approach the Shannon bound~\cite{shannon, shannon2}, these works largely rely on entropy codecs such as Huffman~\cite{huffman} and rANS~\cite{rANS}. Such codecs decode variable-length symbols serially, so sustaining a wide consumer's throughput requires many parallel decoders which prove to be increasingly costly in comparison to the cost of compute reducing with precision. They are also only applied offline/statically to weights, and decompress whole tensors or blocks into memory before compute.

More recent work instead fuses decompression into the GEMM kernel in software itself (Table~\ref{tab:prior}). Here, naturally, weights stay compressed up to the GPU's on-chip memory~\cite{tan2026approaching, zipserv}. The decoding, however, then runs on the same compute units, competing with the computation for registers, shared memory, and issue slots, and can only be hidden when a kernel is sufficiently memory-bound and its tiling leaves spare compute and capacity for it. Such fused kernels therefore are elegant and beat uncompressed baselines for specific GEMM shapes on specific hardware, but are not portable across kernels or hardware.
Table~\ref{tab:prior} summarises these approaches. Keeping arbitrary tensors, including activations and the KV cache, compressed up to the point of consumption thus needs a code that is cheap to decode in hardware and can be built on the fly, and an idiom general enough to serve any tiled kernel.

\section{A consumer-centric compressed storage idiom}
 
The structured nature of tiled programs provides an opportunity to rethink the requirements and boundaries of compression and decompression on-chip. To align with the behaviour of tiled programs, and consequently to enable just-in-time decompression, we lay out concrete terminology, assumptions and requirements for a consumer-centric compressed storage idiom, \textit{Decompresso}.

\subsection{Tiled consumer-centric access patterns}
The selection of a tiled program's block shapes relies on static, regular or affine loop bounds and index functions. This is to allow the compiler to cleanly partition the iteration space into rectangular or skewed blocks. The compiler, aware of the exact access pattern required by the consumer, fixes the placement of each operand in the L1 SRAM banks and the transfers that fill it. Tiled programs can support data-dependent accesses, e.g., page tables in paged attention or expert routing in mixture-of-experts layers, but only at a coarse granularity~\cite{step_sohn}; which block is accessed may be decided at runtime, while the accesses within a block still remain regular and statically known. They do not generally support element-level data-dependent or random accesses. Within a core, the primitive unit of compute, typically a matrix or a vector lane, consumes its operands as a stream in a fixed order and at a fixed rate.
For this known consumption pattern, the compiler can place data in the L1 SRAM banks near the consumer to ensure a continuous, conflict-free supply, which is then read in an \textit{exact, pre-defined order}, generally orchestrated through lightweight AGUs. Tiled programs thus provide the opportunity to specialise the storage idiom to the consumer. We first use abstractions to describe the uncompressed idiom, and then its compressed version.

Figure~\ref{fig:storage_idiom} (left) illustrates an example layout of data for the operation $C[:,j] \mathrel{+}= A[:,k]\,B[k,j]$. The L1 memory of a core holds multiple \textit{operands}, organised as operand $\supseteq$ tile $\supseteq$ segment $\supseteq$ record. Each operand, i.e., the block of a tensor mapped to the core, is constituted of multiple \textit{tiles}, where a tile is the unit on which the consumer computes, like $32\times32$ values for a matrix lane. For most programs running on architectures featuring matrix lanes, the tile is the de facto unit of data access. For programs that access partial tiles, or that access the parts of a tile in a different order, the tile may be further broken down into its smallest granularity of addressing, which we call a \textit{segment}. In the figure, a tile of operand $A$ is broken down into segments as per the consumption order of the program, with segment $k$ holding $A[:,k]$. Between different iterations, or for different tiled loops, segments may be accessed in a different order, e.g., a blocked GEMM re-reads the tiles of an operand in a different order for each block it reuses them in. The segment is thus the primitive unit of random addressing for such a program, while within a segment, the program accesses the data sequentially in a fixed order known at compile time. We call a pointer jump from one segment to another a \textit{seek}.

Further, within a segment, we define a \textit{record} as the primitive unit of access of a consumer. A record is a virtual overlay, which means that it is never addressed on its own, but is delivered in order as part of its segment's stream. Different compute units can have different granularities of access, e.g., a matrix lane and another accelerator in the same core may read a different number of values of each operand in parallel, so the width of a record matches the access width of its consumer. A record can span multiple banks to ensure conflict-free parallel access to data at the rate the consumer requires; consequently, a segment and an operand can span multiple banks too. In the figure, the matrix lane computes one output tile $C[:,j]$ as a sequence of steps over time, reading the entire tile of $A$. Each step consumes one record of $A[:,k]$, so the read of segment $k$ is served as a stream of records in a fixed order set by the hardware, and the program seeks between such segments over time, e.g., back to segment $0$ for the next $j$.
The segment size therefore sets the granularity of a program's random access. At one extreme, the segment is the same as the tile, when the kernel only accesses and seeks between entire tiles, while at the other extreme, the segment is a single record, effectively devolving into totally random access. So, even access patterns such as sliding windows map onto segments, as long as the stride is a multiple of the segment size. 

 \subsection{Compressed storage idiom}
\label{sec:decompresso_idiom}
We now specialise the same storage idiom for lossless compression. Figure~\ref{fig:storage_idiom} (right) shows the compressed counterpart of the tile.
The first design choice in a compressed storage idiom is its granularity of indexing, i.e., the unit that must remain addressable in compressed space. Traditionally, this has been the cache line in cache compression, while works aware of access patterns have explored compressing multiple cache lines~\cite{morc}. For tiled programs, this granularity is naturally the segment, since there is no random access inside a segment's record stream. The idiom therefore maps each uncompressed segment one-to-one to a compressed segment, with metadata stored explicitly or recomputable in hardware, that recovers addressability at the start of every segment. This preserves the ability to seek to any segment on demand, while records within a segment give up their individual addressability.

The second design choice is the size of a compressed segment, rather, the variation in its size. By the \textit{pigeonhole} principle, no lossless encoding can compress every possible input value, so any fixed compressed size that holds all inputs is at least the raw size. Storing a compressed segment in an a priori fixed, smaller space thus needs an overflow path. For instance, LCP~\cite{lcp} compresses each line of a page to a fixed target size and stores lines that do not fit uncompressed in an exception region, making the page itself variable in size. Variable length can therefore be raised to a coarser level, but is inevitable eventually. For tiled programs, fixed-size segments with such an exception region would send the decoder to a second location in the middle of a segment's stream, breaking the contiguous, in-order read the consumer relies on. We therefore allow segments to be variable in length. 

Allowing variability in segment sizes is amenable because it allows segments to fall back to uncompressed whenever compression does not pay off or the segment fails a rate check discussed later. So, a fully uncompressed tile is simply a special case of the compressed idiom. Composing multiple variable-length segments means that the variable length then surfaces at the level of the tile, and consequently the operand block, turning this into an allocation problem the compiler must fix ahead of time. For offline encoding, like for weights, the compiler knows each tile's exact size, but for runtime data, the sizes of a tile's segments are unknown beforehand. Such compression-awareness in the compiler is later discussed in (\S\ref{sec:compiler}).

Variable-length segments make storage easy, but now impose three requirements on the decoding-side of the idiom. First, \textit{rate}: the decoder must be able to sustain record reads to the consumer in the exact order and at the rate of an uncompressed read, with no extra stalls beyond those of an uncompressed read. In other words, the consumer should be oblivious to the decoder, restoring each exact uncompressed record at the consumer's port without unexpected stalls. Second, \textit{order}: within a segment, compressed records are stored in the predetermined consumption order, so the decoder locates each record from the lengths of the records before it. The arrangement of values inside a record is unrestricted, as long as the decoder restores it at consumption and serves the values back in parallel. Third, \textit{independence}: a segment must be decodable without any other segment, so descriptors including the dictionary are fixed and stored before the operand is encoded.

The static nature of tiled programs also means that the hardware fixes only the finest granularity of access, i.e., the smallest segment size, and thereby the maximum metadata capacity. Knowing a kernel's exact access pattern, the compiler can instead pick a coarser segment size, storing fewer seek points, relaxing decoding constraints and saving descriptor traffic. 

\subsection{Decompression placement}
\label{sec:decompress_placement}
The idiom defines the semantics of the boundary at which compressed data meets an uncompressed consumer, so the decoder can sit at different points in the hierarchy (Fig.~\ref{fig:decompressor_placement}), each binding differently to the idiom's requirements. Conventionally, it sits at the memory controller (\textcircled{1}), compressing only off-chip traffic (\S\ref{sec:bg_memcomp}). Moving it into the core, on the L1 fill path (\textcircled{2}), makes the DMA filling the L1 the consumer. Each segment is then an entire transfer block, and the \textit{rate} requirement relaxes to an average throughput, since such transfers are asynchronous and double-buffered, but L1 still holds raw data. Placing it at the compute unit's read port (\textcircled{3}) instead enforces all three requirements strictly, but in return L1 holds compressed data, which can later be shared with other cores, and the capacity becomes usable by the program, e.g., for retiling. 

Which placement is viable depends first and foremost on whether a backing store exists. NoC-based spatial and tiled accelerators~\cite{wormhole, mtia, cerebras_wse2, tileloom} have no shared level that retains the compressed copy, as an LLC does; cores instead share operands directly from their L1s, so an operand decompressed at fill is forwarded to other cores uncompressed, bottlenecking the NoC. On SRAM-only chips, the SRAM is the only storage, so data stays compressed only if it is decompressed at consumption. Decompressing at fill also means that a requester must know each compressed transfer's offset and size in advance, and since responses to outstanding transfers interleave at the core's ingress, the decoder needs either one decoding context per in-flight transfer, costing hardware, or a staging buffer in L1 that is decoded separately, costing L1 capacity and bandwidth.
Decompressing at consumption, by construction, only reduces the bytes transferred, stored, and read from and written to L1, compared to an uncompressed execution, and the \textit{rate} requirement ensures the decoder does not stall the consumer. Decompressing at fill adds a stage between arrival and use, and near the transition from memory- to compute-bound, where the staging buffer competes with tiles for L1, it can fall below uncompressed execution. We therefore place Decompresso's decoders at consumption.

\section{Decompresso Codec and Microarchitecture}
\label{sec:codec}
\begin{figure}
    \centering
    \includegraphics[width=\linewidth]{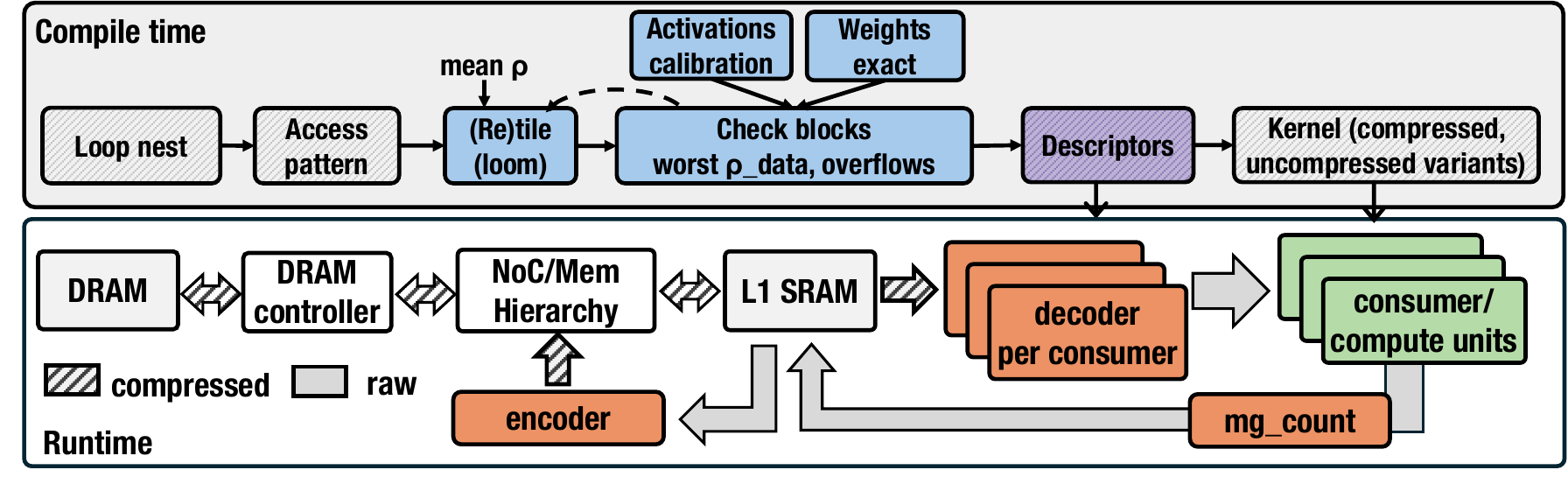}
    \caption{Compression-aware compilation and just-in-time (de)compression.}
    \label{fig:framework}
\end{figure}

While the storage idiom and its semantics are general and portable to any architecture meant to accelerate tiled programs, realising it requires the co-design of the encoding, the hardware, and the compiler  (Fig.~\ref{fig:framework}). At compile time, the compiler retiles each kernel around compressed operand footprints and emits its descriptors; at runtime, data stays compressed from DRAM through the NoC into L1, where a consumer-centric decoder restores it just in time, while outputs are compressed on their way back for the next consumer.

\begin{figure}
    \centering
    \includegraphics[width=0.8\linewidth]{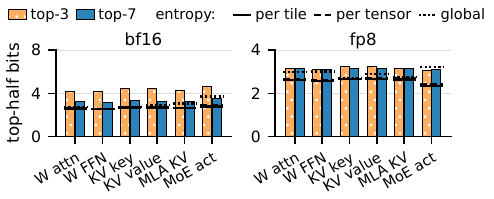}
    \caption{Top-half bits retained after compression for top-3 and top-7 ES codes against the order-0 entropy.}
    \label{fig:topk_entropy}
\end{figure}
\begin{figure}
    \centering
    \includegraphics[width=0.9\linewidth]{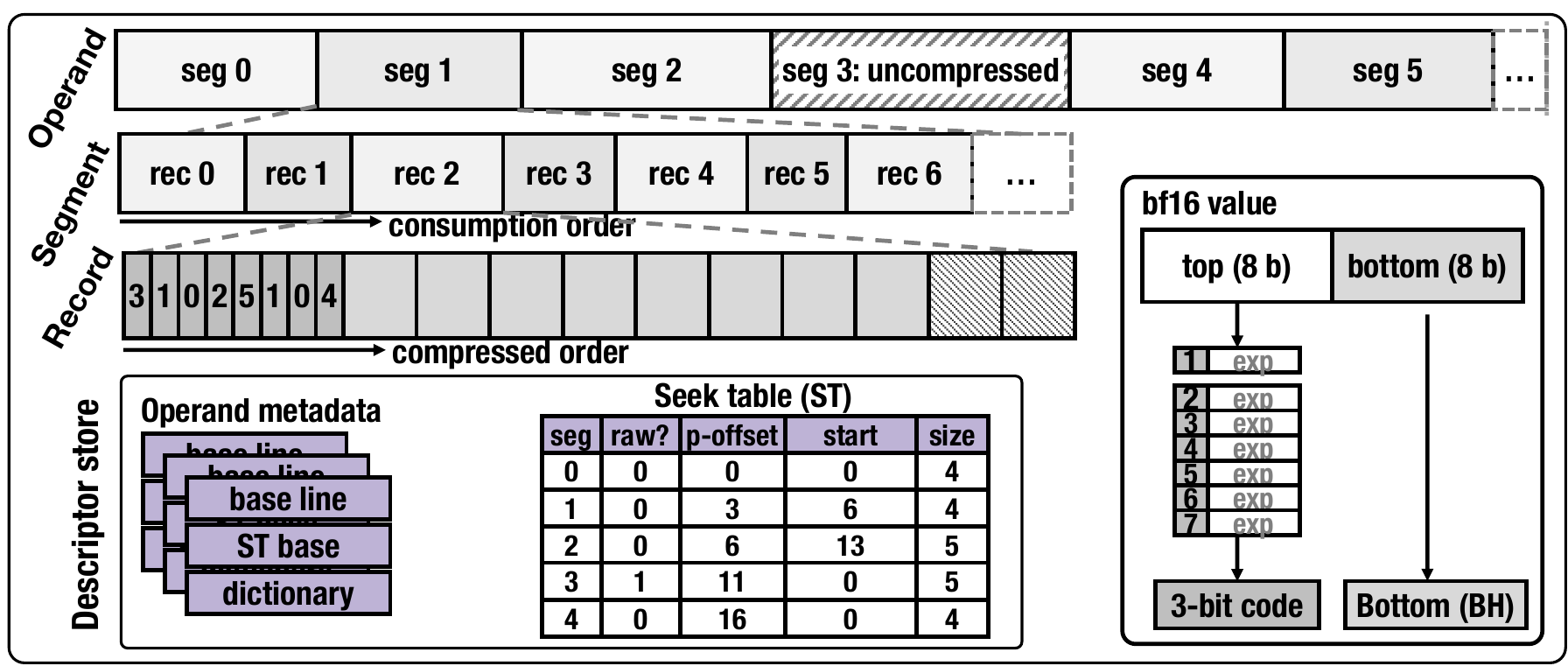}
    \caption{Decompresso data layout realised with an exponent-similarity based encoding.}
    \label{fig:compressed_layout}
\end{figure}
\begin{figure}
    \centering
    \includegraphics[width=0.9\linewidth]{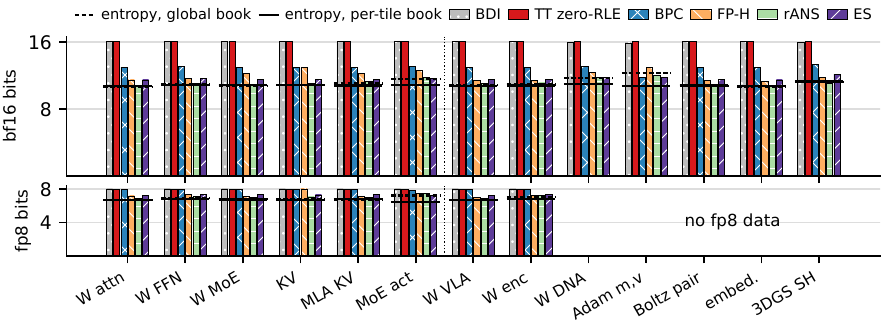}
    \caption{Decompresso ES compressed size vs other codecs.}
    \label{fig:storage}
\end{figure}
\begin{figure*}
    \centering
    \includegraphics[width=0.9\linewidth]{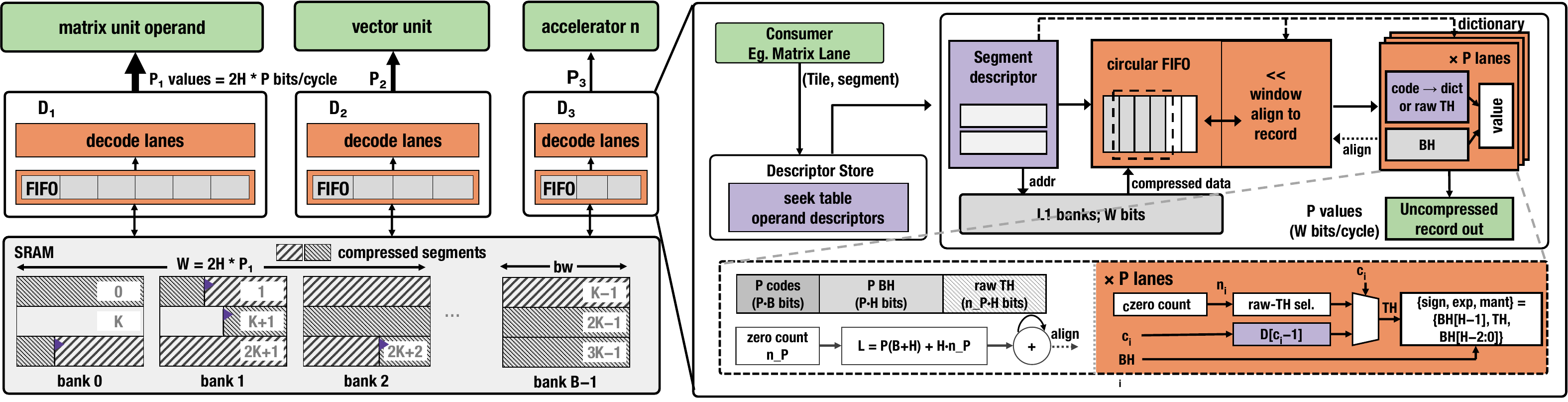}
    \caption{Decompresso-ES decoder microarchitecture.}
    \label{fig:decompresso_architecture}
\end{figure*}

As discussed in \S\ref{sec:bg_tensorcomp}, the top half (TH) of the bits of a floating-point value, including in the now widely used bf16 and fp8 formats, has a much lower entropy than its bottom half (BH)~\cite{bdi, fpc, neuzip, zipnn}. Building on this, we move the sign bit to the bottom half, so that the top half is exactly the exponent field (8 bits for bf16, 4 for fp8). We encode the top-k frequent exponents in the data using a $log_2(k+1)$ bit code for compression and call the phenomenon of repeated exponents in a chunk of data \textit{exponent similarity} (ES). Compared to entropy-based schemes, ES trades off a small amount of compression for a decoder small and fast enough to be duplicated per consumer, which is exactly what Decompresso requires.

Decompresso's storage idiom gives us an additional benefit in exploiting ES. The compressibility of data depends on the granularity at which the code is fixed: a code fixed over a smaller chunk of data fits that chunk better, so the entropy of all data of a class, say, all weights, is never lower than that of a tensor, which in turn is never lower than that of a single tile. Fig.~\ref{fig:topk_entropy} shows that a single global code pays heavily for data that drifts across tensors, such as KV values and MoE activations, while per tensor and per tile the entropy is nearly identical. In other words, values within a tensor, while not exactly equal, cluster around the same few exponents across all of its tiles. Since tiles are also the granularity of data transfer, we fix the code per tile, so the dictionary is just $K$ exponents per operand tile. Using $B = 3$ bits to encode the top-7 exponents of each tile, with code \texttt{000} reserved as an escape for an outlier whose top half is stored raw, brings the data close to its top-half entropy limits. Accounting for the full value, top-7 is within a few percent of the per-tile and per-tensor entropy for both bf16 and fp8, highlighting how prevalent exponent similarity is.

\textbf{Data layout.} The bits in Fig.~\ref{fig:topk_entropy} are still an ideal case, excluding the seek metadata and any packing or fragmentation overheads. Fig.~\ref{fig:compressed_layout} illustrates how we lay out top-$K$ encoded data according to Decompresso's storage idiom. For a fixed seek granularity, each segment is either compressed or, if its compressed form would stall the decoder, e.g., on a burst of escaped values, left plain (\S\ref{sec:encoder}). The metadata that realises Decompresso's semantics is laid out per segment in a \textit{seek table} incorporating a plain bit, the segment's offset and its length. Each operand tile owns one block of seek-table entries, and its descriptor holds a pointer to the tile's data, the start of its seek block and its exponent dictionary.
Within each record, the compressed data is laid out as $\langle$encoded TH, raw BH, raw TH$\rangle$. First there are the $B$-bit codes of all top halves of the record, in the order of the uncompressed layout, then all bottom halves, again in order, and finally the raw top halves of all escaped values, in order, forming the record's variable-length exception space. The variable length can be quantified from the difference between a compressed value, taking $B + |BH| = 3 + 8 = 11$ bits for bf16, and the much rarer escaped value, taking $B + |BH| + |TH| = 19$ bits. A record of $P$ values therefore spans between $P(B + |BH|)$ and $P(B + |BH| + |TH|)$ bits. A record remains legal even if it is totally uncompressed, and falling back to plain is only dependent on the segment as a whole. 

\textbf{Comparison against other codecs.} Fig.~\ref{fig:storage} compares the resulting size per value against other codecs and the entropy bounds, across tensor classes from LLMs to non-DNN workloads. Schemes designed for integers or pointers, such as BDI~\cite{bdi} get almost no compression in these tensors, while BPC~\cite{bpc} recovers only part of it. ES, despite its simple fixed-length code, lands within about half a bit of rANS and FP-H, and close to the per-tile entropy, compressing bf16 data to about 11 of its 16 bits, i.e., by upwards of 30\%, across classes. For fp8, where the exponent takes up only 4 bits, every codec saves less, and ES still compresses data by up to 10\%.

\subsection{Decoder design}
The decoder's microarchitecture builds on the semantics laid out by the storage idiom. For statically compiled tiled programs, in both the uncompressed and the compressed space, prefetching and indexing into the relevant windows are fully determined ahead of time, which allows the decoder to be fairly simple. Fig.~\ref{fig:decompresso_architecture} illustrates the decoder for Decompresso-ES. The local SRAM consists of $BA$ banks, each with a word size of $bw$, so for a value of $2H$ bits, a bank word holds $bw/2H$ values. A consumer with a record size of $P$ values needs $P \cdot 2H$ bits per cycle in steady state. In the uncompressed space, it therefore reads from $P \cdot 2H/bw$ banks in parallel, which is akin to the compiler \textit{swizzling} data in local memory to ensure no conflicts.

In the compressed space, the problem is just as straightforward. The compiler lays out compressed segments per consumer, straddling the same banks. When the consumer needs to compute on a particular tile, the decoder's task is to prefetch, just in time, or rather just before time, the smallest window guaranteed to hold the consumer's next record, i.e., $P(B + |BH| + |TH|)$ bits. Starting from the segment's seek point in the descriptor store, the decoder fills a circular FIFO with contiguous, coalesced lines from the $P \cdot 2H/bw$ banks, and keeps prefetching the following records and the next segments in the consumer's compiled order, until the FIFO is full.

Within this window, the record is guaranteed to be contiguous, starting from its first bit in the known order $\langle$encoded TH, raw BH, raw TH$\rangle$. Since the encoded TH and raw BH are fixed-length, all $P$ values are decoded in parallel. A $P$-wide prefix count of the \texttt{000} codes gives each escaped value its index in the raw TH tail, and selects between the dictionary entry and the raw top half for the final decoded value. The total count also gives the record's length, and is fed back to shift the window to the next record. Since the encoder certifies at write time that every compressed segment decodes without stalling (\S\ref{sec:encoder}), the stream, once started, never stalls, and the decoder ends up as a simple, variably shifting window.

\subsection{On-the-fly encoder}
\label{sec:encoder}
While ES encoding is trivial offline, where the statistics of the values are known, keeping runtime data compressed, i.e., compressing a result before its next consumer reads it, requires on-the-fly compression at the producer. The encoder must first find the similar exponents at the granularity the next consumer reads, and then encode the data with that dictionary, falling back to plain segments wherever the decoder could stall.

\begin{figure}
    \centering
    \includegraphics[width=0.9\linewidth]{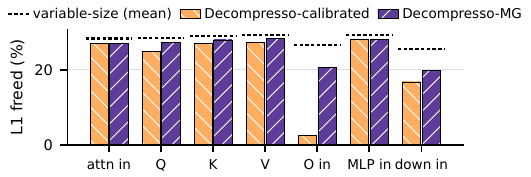}
    \caption{L1 freed per operand tile by on-the-fly compression.}
    \label{fig:encoder_quality}
\end{figure}

We consider two ways of finding the dictionary of runtime data. Since a tensor's similar exponents stay the same across inputs for the same layer, even as its absolute values change, the top-$K$ dictionary of each tensor can be calibrated upfront on representative prompts. To avoid relying on such statistics, however, we instead build an on-the-fly encoder around the Misra-Gries heavy-hitters algorithm~\cite{misra-gries}, which approximates the most frequent values of a stream with $k$ counters: for each incoming value, \textit{mg\_count} increments its counter if the value is already tracked, else claims a free counter, and if none is free, decrements all counters. A few cheap registers and counters per lane thus find the top-$K$ similar exponents. mg\_count thus sits on the L1 write path, while outputs stay uncompressed in L1 and are encoded only on writeback (Fig.~\ref{fig:framework}). 
mg\_count costs only about 0.25\% of a core, and finds a good approximate top-$K$, freeing more L1 than a calibrated dictionary (Fig.~\ref{fig:encoder_quality}), so we use it for the rest of this work.

\begin{figure}
    \centering
    \includegraphics[width=0.75\linewidth]{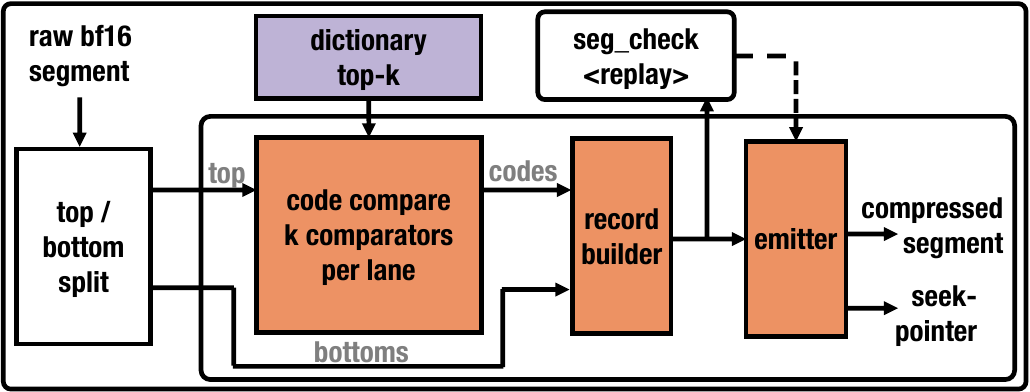}
    \caption{On-the-fly exponent-similarity encoder.}
    \label{fig:encoder_arch}
\end{figure}

Fig.~\ref{fig:encoder_arch} illustrates the architecture of the encoder. It splits each value into its top and bottom halves, compares the top half against the $K$ dictionary entries, and emits the matching code, or an escape. A \textit{record builder} then packs each record in the order $\langle$codes, raw BHs, raw THs$\rangle$, and packs the variable-length records into lines. Meanwhile, a \textit{seg\_check} replays the decoder's entire read of the segment, including its prefetch into the next one, checking for every record that the line holding its last bit has arrived in the decoder's FIFO by the cycle the consumer asks for it. Since a violation is known only at the segment's last value, the encoder then rewinds to the segment's start and rewrites it plain, which streams at one line per record, exactly like an uncompressed read, at the cost of re-sending one segment. Finally, the encoder emits each segment's seek entry into the descriptor store.

\subsection{Compression-aware compilation}
\label{sec:compiler}
Keeping operands compressed in L1 makes compression a mapping problem (Fig.~\ref{fig:framework}, top), since a schedule chosen for uncompressed operand sizes leaves the freed capacity unused. Incorporating compression into the CP-SAT based mapper~\cite{loom} essentially involves rescaling the coefficients of the operands held compressed, using two ratios. With $\rho$ the compression ratio (raw:compressed), each operand $X$ is allocated a fixed \textit{slot} in L1 that must hold any of its blocks, and is thus sized by a \textit{slot ratio} $\rho^{\text{slot}}_X$ no larger than the $\rho$ of its least compressible block.  For a GEMM with both inputs compressed, say, the double-buffered input blocks then occupy $2(m/\rho^{\text{slot}}_A + n/\rho^{\text{slot}}_B)k_t$ values instead of $2(m+n)k_t$, while the $mn$ accumulator, or the output block, stays raw. Transfers, on the other hand, are scaled by the operand's \textit{mean} ratio, including its metadata, i.e., the seek table and dictionary, which is appended as a descriptor to the start of its compressed stream, and on arrival lives in the per-core descriptor store rather than in L1.

\begin{figure}
    \centering
    \includegraphics[width=0.85\linewidth]{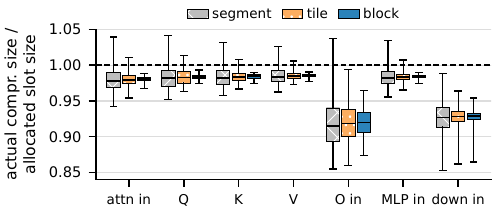}
    \caption{Actual compressed size vs the allocated slot size; $>$ 1 $\implies$ switch launch to  uncompressed slot in L1.}
    \label{fig:guard}
\end{figure}

For weights, compressed offline, the slot ratio is simply that of the worst block. Runtime data, however, poses a more fundamental problem: its compressed size is unknown when the compiler picks the consumer's block shapes. Sizing its slot for the worst case, i.e., uncompressed, would leave the freed capacity unusable, while sizing it any smaller risks an \textit{overflow}, i.e., a block of poorly compressible values that does not fit its slot. Here, we rely on two observations. First, a block overflows its slot only if the total of all its segments does, so the variation across segments and tiles averages out within a block, and the larger the block, i.e., the more reuse the compiler extracts, the closer its ratio lies to the mean (Fig.~\ref{fig:guard}). Second, an overflow can always just absorb the hit in performance and still not be worse than uncompressed, so it need not be handled in hardware at all. We therefore calibrate the slot ratio of each layer's runtime operand as its worst block over representative inputs, plus a margin. Each consumer is then compiled twice: once with its runtime operand at this calibrated slot, and once re-tiled with an uncompressed slot, while the operand itself, and its transfers, stay compressed. The producer's encoder keeps a running count per consumer block and raises a sticky flag on an overflow, and the consumer reads the flag at launch and picks its variant. While individual segments exceed the calibrated slot by up to 28\%, only 0.4\% of a Qwen3-32B step's kernel launches (0.6\% for GLM-5.3) fall back to the uncompressed slot, over 72 chats from~\cite{oasst}. 
The gap between the mean ratio and the slot ratio in Fig.~\ref{fig:encoder_quality} is the cost of allocating at compile time. It is small for weights, whose slot matches their worst block, and larger for runtime data, whose calibrated slot must also absorb input-to-input variation, e.g., a slot of 79.5\%  against a mean of 73.4\% for the input of Qwen3-32B's output projection, where poorly compressible blocks cluster. 

\section{Evaluation Methodology}
To demonstrate the effectiveness of the compressed storage idiom and highlight its generality to access patterns and applications, we study a wide variety of kernels spanning LLM serving, vision and speech encoders, diffusion, robot policies, and non-DNN workloads (Table~\ref{tab:workloads})~\cite{glm5.3, qwen3, evo2, whisper, siglip, qwen-image, pi0.5, groot, alpamayo, cohere_embed_v3, mip-nerf-360, tsdf_octree}. For each model, runtime data like KV caches and activations are captured from inference runs on a GPU, and the datasets are named in the table.


  \begin{table}[t]
  \centering
  \footnotesize
  \caption{Evaluated workloads. $M$: seq; b: batch; C: chunk}
  \label{tab:workloads}
  \setlength{\tabcolsep}{4pt}
  \renewcommand{\arraystretch}{0.8}
  \begin{tabularx}{\linewidth}{@{}l X@{}}
    \toprule
    Workload & Kernels and settings \\
    \midrule
    \multicolumn{2}{@{}l}{\emph{LLMs}} \\
    Qwen3-32B & QKV, O, FC1, FC2, LM head ($M$ 16--4K);
      GQA decode (b16--1K @4K--128K);
      flash-attn.\ prefill(P2K--32K; C128--4K @8K/32K);
      steps: decode b128@8K, prefill P8K;
      AdamW \\
    GLM-5.3 & QKV-a, dense and MoE FC1, indexer,
      LM head; sparse MLA decode;
      steps: decode b16@128K, chunked prefill C512@32K \\
    Evo 2 7B & decode step, b1@128K \\
    \midrule
    \multicolumn{2}{@{}l}{\emph{Vision, speech, robotics}} \\
    Whisper-L3-turbo & encoder FC1, one 30\,s clip \\
    SigLIP2 so400m & FC1, 16 images at 384\,px \\
    Qwen-Image & adaLN modulation, CFG pair \\
    $\pi_0$ & action-expert FC2, 50-action chunk \\
    $\pi_{0.5}$ & full chunk: 3 cameras, 10 flow steps \\
    GR00T-N1.6 & FC2 (114-tokens); step: 1 camera, 4 flow steps \\
    Alpamayo-R1 & ViT FC1, O prefill (16 images, 3K-token prompt);
      full step: 40 reasoning tokens, 10 flow steps \\
    \midrule
    \multicolumn{2}{@{}l}{\emph{Search, graphics, mapping}} \\
    Cohere embed-v3 & vector scan, 1M vectors, 16--1K queries \\
    3DGS (Mip-NeRF 360) & preprocess, bonsai (1.2M) / bicycle (6.1M Gaussians) \\
    TSDF octree & one-level downsample, 4 cameras, 1\,cm voxels \\
    \bottomrule
  \end{tabularx}
\end{table}

\subsection{Tiled Programs and Compilation}
Every kernel in Table~\ref{tab:workloads} is written in Helion~\cite{pytorch_helion}, a language for tiled programs that allows symbolic lowering. We compile them with Loom~\cite{tileloom}, an open-source compiler for tiled programs onto spatial dataflow architectures. Loom takes the architecture and performance description in its MLIR dialect (MLAR), uses CP-SAT to find the optimal block shapes and schedule for each kernel, and reports their performance and other statistics like memory accesses. MLAR lets us sweep DRAM bandwidth, L1 capacity, etc to study the efficacy of Decompresso. We extend Loom as discussed in \S~\ref{sec:compiler}. 

\subsection{Performance Evaluation}
We take Tenstorrent's Wormhole (n150) as the baseline architecture for incorporating Decompresso.
A Wormhole chip is organized as a 2D mesh of Tensix cores, where every core contains a matrix engine, a vector engine and a local SRAM scratchpad (L1), and cores communicate over two independent NoCs with 32\,B/cycle links.
The n150 exposes an $8{\times}8$ grid of 64 Tensix cores at 1\,GHz, delivering a peak of 131~TFLOP/s at HiFi2 fidelity, and 288\,GB/s of GDDR6 bandwidth. Each core has 1.5\,MB of L1 in 16 banks, each with a 128b port. The basic tile for the matrix engine is $32{\times}32$. Loom's MLAR includes a model of Wormhole, which we calibrate and validate by microbenchmarking on a real n150. We also validate Loom's generated baseline schedules and their performance against the vendor-provided library, tt-nn, by running them on the wormhole chips for kernels where it is available, and confirm that Loom matches or beats tt-nn on those kernels, ensuring a strong baseline. Finally, we incorporate Decompresso into tt-sim~\cite{tt-sim} and validate end-to-end kernel execution, including the compression and decompression paths, against uncompressed execution. We separately validate the codec model against its RTL implementation.

\subsection{Decompresso Hardware Implementation}
We write parameterized RTL for Decompresso's decoder and encoder, with the tile size, segment size, code width, decoder width and number of decoder units as parameters. Our final design uses 1024-value tiles, a 7-entry dictionary per tile (3-bit codes plus an escape), and segments of 128 values which suffice for the access patterns of our kernels. We place five 128-bit decoder units per core, one at each unpacker read port of the Wormhole L1, and put the mg\_counter's on the L1 write path and encoders on the L1-to-DRAM storeback path. We synthesise the RTL with Synopsys Design Compiler in a commercial 22\,nm FDSOI node at 1\,GHz to obtain the area. We synthesise the L1 banks and the descriptor store SRAM with the foundry-provided memory compiler. Energy is computed from the access counts Loom reports for each kernel. We consider DRAM at 7.5\,pJ/bit and compute energy calibrated against the measured power of a Wormhole n150 running high utilization matrix multiplications. For the L1, decoder and encoder energies, we use switching activity from representative kernels to estimate energy from the synthesised designs and scale the estimates to Wormhole's 12\,nm node. Static power includes the measured idle power of the n150 and the leakage of the added logic and SRAM. Our synthesis results imply a 1.6\% area overhead per core, using the L1 area from the foundry memory compiler and conservatively assuming that L1 occupies half the core area. We also estimate the overhead relative to Wormhole's total reported die area~\cite{wormhole-area}. Scaled to 12\,nm, Decompresso adds 1.4\,mm$^2$ across all 80 Tensix cores, or 0.2\% of the 670\,mm$^2$ die~\cite{wormhole-area}. For the rest of the paper, we conservatively charge the 1.6\% area overhead per core.

\section{Evaluation Results}
\begin{figure*}
    \centering
    \includegraphics[width=0.9\linewidth]{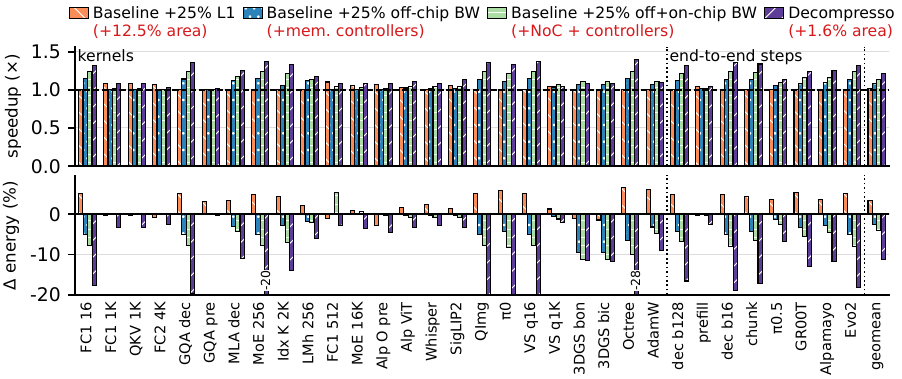}
    \caption{Decompresso speedup and energy over the baseline, and over the baseline fortified with additional capacity or bandwidth, across the application kernels.}
    \label{fig:headline_speedup_energy}
\end{figure*}

\begin{figure}
    \centering
    \includegraphics[width=0.9\linewidth]{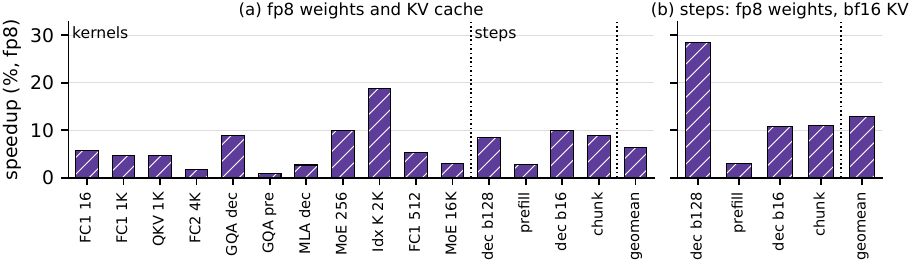}
    \caption{Decompresso speedup over uncompressed at fp8.}
    \label{fig:speedup_fp8}
\end{figure}

Fig.~\ref{fig:headline_speedup_energy} illustrates Decompresso's benefits over an uncompressed baseline in both performance and energy. Decompresso achieves a gmean 25\%, and up to 40\%, increase in performance across the kernel suite, at a small area cost of 1.6\% per core. To understand this speedup, we further include the baseline strengthened with 25\% additional L1 capacity per core, or with 25\% additional bandwidth, either just off-chip, i.e., DRAM bandwidth, or both DRAM and on-chip NoC bandwidth. Adding 25\% L1 capacity costs 12.5\% additional area per core. For non memory-bound kernels, like some prefill stages or the big fully connected layers of GLM, this added L1 fits a better tile and amortises fetched operands, providing up to 10\% speedup, but provides no benefit on memory-bound kernels. The added DRAM bandwidth, on the other hand, provides close to no benefit on compute-bound kernels, and nearly 15\% on memory-bound kernels, beyond which the on-chip NoC loses its headroom and becomes the new bottleneck. Even boosting the NoC alongside, which costs substantial resources and architectural changes, achieves only a gmean 14\% speedup. Decompresso, with merely 1.6\% added area per core, outperforms even this strong baseline by 7-8 percentage points on average, and by up to 16. Further, for a lower precision like fp8, where compression is harder as the 4-bit exponent leaves fewer redundant bits, Fig.~\ref{fig:speedup_fp8} shows that Decompresso still achieves a gmean 7\%, and up to 19\%, speedup.

Decompresso is \textit{always} better in terms of energy. The added L1 provides little performance improvement, but the leakage and slightly larger access cost of the additional SRAM mean it ends up consuming more energy than the baseline. Both added-bandwidth cases save some energy by finishing sooner, but still move every uncompressed byte from DRAM, and given the high pJ/bit of off-chip transfers, they substantially lose to Decompresso, which saves 12\% energy on average and up to 28\%.

\begin{figure}
    \centering
    \includegraphics[width=0.9\linewidth]{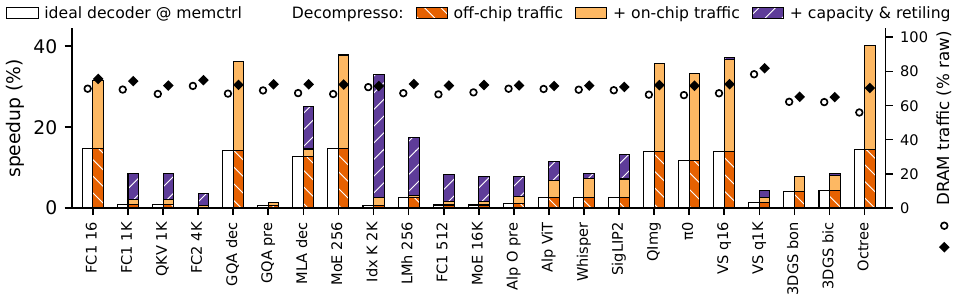}
    \caption{Speedup over the raw baseline of an ideal conventional decoder at the memory controller, and of Decompresso, broken down by where data stays compressed. Right: off-chip traffic as \% of raw for ideal (\textopenbullet) and Decompresso ($\blacklozenge$).}
    \label{fig:speedup_breakdown}
\end{figure}

\subsection{Performance breakdown}
Given the multiple interacting causes of the speedup, Fig.~\ref{fig:speedup_breakdown} breaks it down by where data stays compressed, and compares it against an ideal, conventional decoder (Table~\ref{tab:prior}) at the memory controller that decodes entropy-bound compressed data with no throughput cap. As expected, most off-chip bandwidth bound kernels gain significantly once off-chip traffic is compressed, effectively transferring more data over the same bandwidth. However, this gain saturates at about 14\%. On-chip bandwidth is typically provisioned with only some \textit{headroom} over the much lower off-chip bandwidth, so it rarely shows up as the bottleneck, but this headroom assumes that off- and on-chip traffic scale together, which compressing only off-chip traffic breaks. On Wormhole, which, like other spatial dataflow architectures, has no L2 to back data fetched from off-chip, the same NoC bisection bandwidth that broadcasts data from DRAM is also used by the cores to share and reuse it. The ideal decoder saturates at the same point, despite compressing off-chip traffic to about 65--70\% of raw, against 70--75\% for Decompresso's simpler code. Keeping data compressed on-chip, i.e., decoding it in the core,  nearly doubles the gain for kernels like Qwen3-32B's GQA decode. Decompresso's simple code thus trades fetching slightly more data from off-chip for the far larger gain of keeping data compressed on-chip. Finally, the last stack captures what keeping data compressed in L1 enables beyond off-chip bandwidth. Staging operands compressed in L1 enables better tiling and reuse, so non-memory-bound kernels, and kernels at the cusp of being compute- or memory-bound, gain most from it.

\subsection{Impact of just-in-time compression}
\begin{figure}
    \centering
    \includegraphics[width=0.9\linewidth]{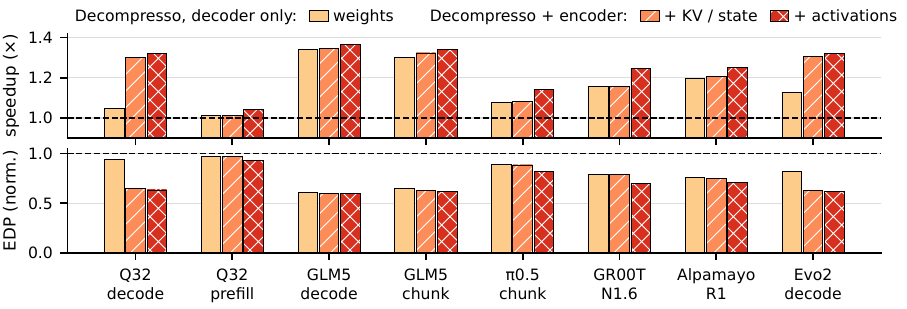}
    \caption{Ablation of speedups with just-in-time compression using the encoder for long-lived (KV) and short-lived (activations) runtime data.}
    \label{fig:jit_ablation}
\end{figure}
Fig.~\ref{fig:jit_ablation} breaks down Decompresso's speedup by which data is compressed, across three regimes: weights, compressed offline as is typical; persistent state such as the KV cache, compressed either page-wise at runtime or by the on-the-fly encoder; and activations, which rely entirely on the on-the-fly encoder. For MLA decode, or chunked prefill like that of GLM-5.3, compressing the weights offline delivers almost all of the benefit. For Qwen3-32B and Evo2 decode, on the other hand, the KV cache traffic dominates, and compressing it at runtime raises the speedup from 1.05$\times$ to 1.30$\times$ and from 1.12$\times$ to 1.30$\times$, respectively. Finally, for the robotics workloads, compressing activations on the fly contributes a third to a half of the benefit, e.g., raising $\pi_{0.5}$'s speedup from 1.07$\times$ to 1.14$\times$. \textit{Overall, just-in-time compression raises the geomean speedup from 1.15$\times$ to 1.24$\times$, contributing nearly 40\% of the gain, and is thus necessary for Decompresso to generalise beyond LLM decode, and to amortise the cost of the added decoders across all workloads.}

\subsection{Response of different kernel classes}
\begin{figure}
    \centering
    \includegraphics[width=0.9\linewidth]{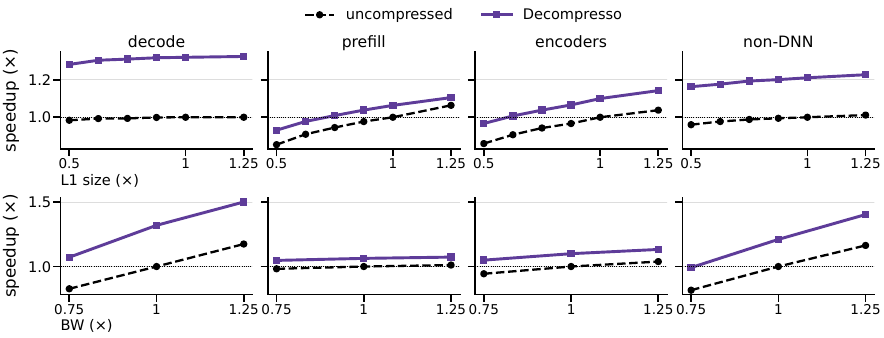}
    \includegraphics[width=0.9\linewidth]{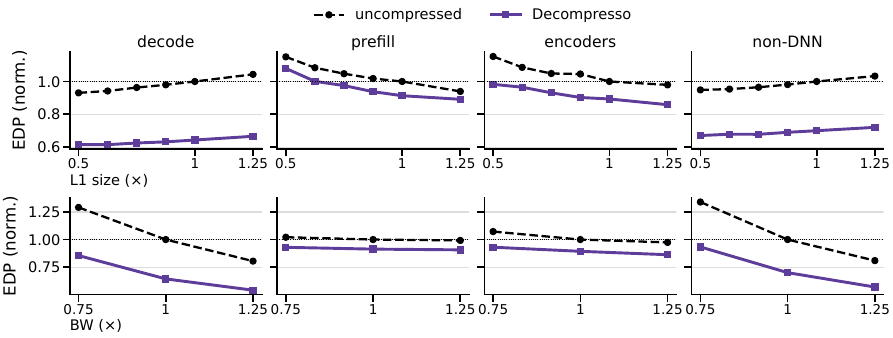}
    \caption{Speedup and EDP for different classes of kernels, with and without Decompresso, with varied bandwidth and on-chip capacity. Decompresso at 0.75$\times$ bandwidth and capacity still has comparable performance and better EDP than the baselines with 1.25$\times$ bandwidth or capacity.}
    \label{fig:kernel_classes}
\end{figure}
Fig.~\ref{fig:kernel_classes} shows the varied response of different classes of kernels, where the decode and non-DNN kernels we evaluate are typically memory-bound, while the prefill and encoder kernels are typically compute-bound. Changing the L1 capacity barely affects the memory-bound kernels: a smaller L1 means smaller tiles and lower reuse, which increases traffic, but the off-chip bandwidth wall already limits them, and the smaller SRAM's lower energy in fact slightly improves their EDP. Compute-bound kernels, on the other hand, lose performance with a smaller L1, which pushes them toward the memory-bound regime and further exacerbates the fixed costs paid every time a new tile is computed on. Conversely, compute-bound kernels barely respond to the memory bandwidth, while decode kernels respond nearly linearly. Interestingly, Decompresso, by keeping the data compressed through the hierarchy, sees the best of both, i.e., both the bandwidth and the compute gains.

\subsection{Impact of encoding scheme}
\label{sec:encoding_schemes}
\begin{figure}
    \centering
    \includegraphics[width=0.9\linewidth]{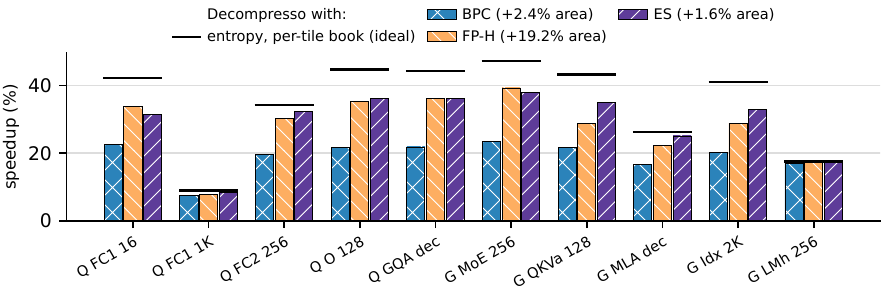}
    \caption{Decompresso speedup with different encodings.}
    \label{fig:speedup_encoding_schemes}
\end{figure}
Since the compressed idiom's semantics are general, Fig.~\ref{fig:speedup_encoding_schemes} evaluates Decompresso with different encoding schemes (compression ratios in Fig.~\ref{fig:storage}). Bit-plane compression (BPC), another lightweight scheme, costs 2.4\% area per core when extended to support Decompresso, only slightly above ES's 1.6\%, but provides lower compression and consequently, smaller speedups. An ideal entropy code with per-tile codebooks would bring Decompresso close to 40\% speedup on most kernels, but such codes are costly to decode at the consumer's rate and cannot easily be built on the fly. FP-H, relying on Huffman codes fixed a priori, gets similar or better compression than ES, but at a cost of 19.2\% area per core. ES thus proves to be the best scheme, with low area overhead and high speedups.

\subsection{Storage benefits for SRAM-only accelerators}
\label{sec:sram_only}
\vspace{-1mm}
\begin{table}[t]
\centering\footnotesize
\caption{Reduction in SRAM-only accelerator chips required for low-batch inference with just-in-time decompression.}\label{tab:sram-units}
\renewcommand{\arraystretch}{0.7}
\begin{tabular}{@{}lrr@{}}
\toprule
Model (bf16) & Groq LPUv1 chips & Cerebras WSE-3 wafers \\
\midrule
Llama 70B& 662 $\to$ 514 & 4 $\to$ 4 \\
Qwen3-32B & 310 $\to$ 241 & 2 $\to$ 2 \\
Qwen3-235B-A22B & 2,223 $\to$ 1,724 & 14 $\to$ 11 \\
GLM-5.3 & 7,121 $\to$ 5,320 & 43 $\to$ 34 \\
\bottomrule
\end{tabular}
\end{table}
Keeping data compressed deep into the hierarchy opens up a new opportunity for SRAM-only accelerators like Groq and Cerebras~\cite{groq, cerebras}. They provide ultra-low-latency inference~\cite{semianalysis-groq, xpuathalon, rpu}, but, lack a backing store like HBM, and suffer from a storage wall; at the small batch sizes where their latency matters, typically up to four and often just one~\cite{rpu}, the number of chips is dictated purely by the capacity needed to hold the model. The hundreds to thousands of chips serving a model add a scale-out communication cost, which prior work shows becomes their primary bottleneck~\cite{xpuathalon}. Table~\ref{tab:sram-units} shows the benefits of keeping weights compressed in the local SRAM, i.e., relying on just-in-time decompression. We conservatively compress only the weights, assume 80--90\% of SRAM is usable for them, and compare chips at iso-area, i.e., Decompresso's decoders displace proportional SRAM. The Groq LPUv1 chips and Cerebras WSE-3 wafers needed go down by up to 25\% (1,800 chips) or 9 entire wafers, respectively, for serving a large model like GLM-5.3.

\section{Discussion}

\subsection{Software decompression and GPUs}
\newcommand{\xmark}{\ding{55}}
\begin{table}[t]
\centering
\caption{Speedup over uncompressed execution for Qwen3-32B. Decompresso vs software ZipServ decompression~\cite{zipserv} ported to NVIDIA H100, and software rANS~\cite{tan2026approaching} on Tenstorrent Wormhole n150 (\xmark: not supported)}
\label{tab:gpu_results}
\small
\renewcommand{\arraystretch}{0.75}
\resizebox{\linewidth}{!}{%
\begin{tabular}{@{}lcccc@{}}
\toprule
 & \multicolumn{2}{c}{\textbf{H100}} & \multicolumn{2}{c}{\textbf{Wormhole n150}} \\
\cmidrule(lr){2-3} \cmidrule(l){4-5}
 & Decompresso & SW-ZipServ & Decompresso & SW-rANS \\
\midrule
FA-3, GQA, prefill(4$\times$64K)    & 1.03x & \xmark & 1.02x & \xmark \\
FFN gate+up proj., prefill(16K)          & 1.05x & 1x     & 1.06x & 0.95x \\
FFN gate+up proj., prefill chunk(256)    & 1.22x & 0.39x  & 1.10x & 0.10x \\
FA-3, GQA, decode(32$\times$256K)   & 1.42x & \xmark & 1.38x & \xmark \\
FFN gate+up proj., decode(64)            & 1.36x & 0.46x  & 1.31x & 0.09x \\
\bottomrule
\end{tabular}%
}
\end{table}
We now revisit the approaches in Table~\ref{tab:prior} beginning with its portability to GPUs, which also lets us compare it against fused software decompression.
Since Decompresso's decoders are designed around the bandwidth requirement of their consumer, the same idiom applies to a GPU's Tensor Cores. An H100 SM reads 128\,B/cycle from 228\,KB of shared memory, against 80\,B/cycle from 1.5\,MB of L1 for a Tensix core, decoders being sensitive to bandwidth take up a larger fraction of the local memory they serve. However, Decompresso cumulatively across all SMs still adds only about 0.1\% of its 814mm\textsuperscript{2} die area~\cite{nvidia2023h100}, compared to 0.21\% for Wormhole, as SRAM is a much smaller part of the H100. Its effects on the GPU are then 1) reduced memory transfers and 2) increased operand capacity in shared memory, both of which we emulate on a real H100, for our GQA (FA-3) and FFN (GEMM)  kernels~\cite{shah2024flashattention, Thakkar_CUTLASS} (Table~\ref{tab:workloads}). 

\textbf{Emulation.} Both kernels use a producer warp that issues TMA copies of each operand block into a multi-stage shared-memory ring buffer, from which consumer warpgroups compute. To emulate a compression ratio $\rho$ (\S\ref{sec:compiler}), after filling the $S$ stages as usual, the producer skips the TMA copy, and the GEMM's output writeback for a deterministic fraction $1-1/\rho$ of the remaining blocks~\cite{flashattention3code}, and it signals each skipped block as arrived. The consumers thus run unmodified on the data already resident in that stage, so the kernel moves $1/\rho$ of the bytes from HBM/L2 while performing the same computation; its timing is therefore faithful, though its numerical output is not. Further, to emulate the reduced shared-memory footprint, we shrink each stage's buffers by $\rho$, and pick the larger tiles or deeper pipelines that the freed capacity accommodates, leaving the registers holding uncompressed intermediates unchanged.

\textbf{Results.} We evaluate Qwen3-32B's (Table~\ref{tab:workloads}) against the fastest uncompressed configuration, searched over tile shape, stage count, and rasterisation (median over 50 runs). As Table~\ref{tab:gpu_results} shows, memory-bound decode achieves a speedup close to $\rho$, e.g., 1.42$\times$ for FA-3, where its reduced traffic directly translates to speedup. The non memory bound prefill still gains around 5\% by accommodating deeper pipelines in the freed shared memory. By comparison, ZipServ~\cite{zipserv}, which fuses software decompression of static weights into the GEMM, slows decode to 0.46$\times$, and a prefill chunk, at the cusp of being compute- or memory-bound, to 0.39$\times$, since its decoding runs on the same SMs as the computation, and only matches the baseline in prefill by falling back to a decoupled pipeline. Moreover, it cannot be applied to attention at all, since the KV cache is never compressed. Software rANS~\cite{tan2026approaching}, ported to Wormhole, fares even worse, slowing decode by an order of magnitude, as its decoding competes with the matrix and vector units for the same RISC-V cores. Such fused kernels thus remain elegant for a very specific mix of few GEMM shapes and hardware, but must be re-engineered for every new kernel and architecture, and leave runtime data uncompressed altogether. Decompresso's consumer-centric hardware decoders, on the other hand, can accelerate general tiled kernels.

\subsection{Other Related Work}

\textbf{Memory and cache compression.} On spatial accelerators without a backing store, decoding at the memory controller or the LLC~\cite{fpc, bdi, sc2, hycomp, bpc, lcp, compresso, buddycompression, xorcache} sees only modest benefits before saturating. Even an ideal decoder there, with entropy-bound compression, saturates at about 14\% on bandwidth-bound kernels once the NoC runs out of headroom (Fig.~\ref{fig:speedup_breakdown}). The codecs themselves are, however, orthogonal to where decoding happens, and could be used within Decompresso's idiom, at the costs we quantify in \S\ref{sec:encoding_schemes}.

\textbf{LLM weight compression.} Lossless compression of LLM weights~\cite{dfloat11, neuzip, zipnn} decompresses them into memory before compute, and so only offers a storage benefit, reducing the devices needed to hold a model. Decompresso offers the same storage benefit, extends it to SRAM-only accelerators (\S\ref{sec:sram_only}), and further speeds up execution, not only from compressed weights but also from the KV cache and activations, which these techniques cannot compress (Fig.~\ref{fig:jit_ablation}).

\textbf{Sparse accelerators and compute on compressed data.} Accelerators for sparse tensor algebra come closest to this line of work~\cite{eyerissv2, extensor, sparseacc_survey}. They keep data in a compressed format all the way from off-chip memory up to the processing elements, and further skip zeros at compute, saving not only data movement but also compute cycles and energy. Their formats, however, encode only zeros, and so pay off only when the data is truly sparse. Fig.~\ref{fig:storage} shows that Wormhole's native run-length encoding of zeros achieves close to no compression for the tensors we consider. Decompresso is thus complementary, as the non-zero values of a sparse format could themselves be stored compressed with Decompresso. Similar to sparse accelerators, value level parallelism (VLP)~\cite{carat, mugi} skips repeated computation of the same value. Since an exponent-similarity code already exposes the few exponents shared across a tile, a consumer could likewise compute on each dictionary entry once rather than on every decoded value, which we leave to future work.

\section{Conclusion}
Tiled programs, with their statically known layouts, access orders and throughput demands, no longer need data to be decompressed before it reaches local memory. In this work, we proposed \textit{Decompresso}, a consumer-centric compressed storage idiom in which operands always remain compressed, and addressability is restored just in time, only for the portions and at the granularity the consumer needs. We realise it just in time at both ends: a lightweight exponent-similarity decoder serves each consumer at its expected rate, while a Misra-Gries-based encoder compresses outputs on writeback for their next consumer, and a compression-aware compiler turns the freed capacity into better tiles. At merely 1.6\% area per core, Decompresso provides a gmean speedup of 25\% and saves energy across five domains, can speed up GPU kernels by up to 42\%, and cuts the chips SRAM-only accelerators need to hold large models by up to 25\%. Given the diverse sources of benefits we argue that data should stay compressed as deep into the hierarchy as possible; lightweight, consumer-centric compression can be an \textit{almost} free lunch.

\begin{acks}
 We have used Claude Opus 5.5 to paraphrase and refine parts of this text and our experiments. The authors take full responsibility for the content of this paper.
This work is partially supported by the Ministry of Education, Singapore, under Tier 3 grant MOET32024-0003 and the Advanced Research and Technology Innovation Centre (ARTIC), the National University of Singapore under Grant AFP-RP6.
\end{acks}

\bibliographystyle{ACM-Reference-Format}
\bibliography{references}
\end{document}